\PassOptionsToPackage{full}{textcomp}
\DeclareUnicodeCharacter{2200}{\ensuremath{\forall}} %
\DeclareUnicodeCharacter{2203}{\ensuremath{\exists}} %
\documentclass[a4paper,UKenglish,cleveref,nolineno,autoref]{lipics-v2021}

\pdfoutput=1 %
\hideLIPIcs  %
\nolinenumbers

\title{On Small Area-Universal Quadrangulations}
\title{All Quadrangulations on at most 25 Vertices are Area-Universal}
\title{Slightly Larger Quadrangulations are Area-Universal via Edge-Contraction}

\author{Hwanseo {Lee}}{TU M\"unchen, Germany \and \url{http://www.myhomepage.edu} }{dannyhwanseo@gmail.com}{}{}

\author{Soeren {Terziadis}}{TU M\"unchen, Germany \and \url{http://www.myhomepage.edu} }{stephen.kobourov@tum.de}{https://orcid.org/}{}

\author{Stephen {Kobourov}}{TU M\"unchen, Germany \and \url{http://www.myhomepage.edu} }{stephen.kobourov@tum.de}{https://orcid.org/}{}

\authorrunning{H. Lee, S. Terziadis and S. Kobourov} %

\Copyright{H. Lee, S. Terziadis and S. Kobourov} %

\ccsdesc[500]{Mathematics of computing~Graph enumeration}
\ccsdesc[500]{Theory of computation~Computational geometry}

\keywords{Computer-aided approach, Quadrangulation, Area Universality} %

\category{} %

\relatedversion{} %

\acknowledgements{We thank {name anonymized} for help with finding the counter-example graph $Q_{26}$ of Section~\ref{sec:counter} via a frontier AI system.}%

\EventEditors{John Q. Open and Joan R. Access}
\EventNoEds{2}
\EventLongTitle{42nd Conference on Very Important Topics (CVIT 2016)}
\EventShortTitle{CVIT 2016}
\EventAcronym{CVIT}
\EventYear{2016}
\EventDate{December 24--27, 2016}
\EventLocation{Little Whinging, United Kingdom}
\EventLogo{}
\SeriesVolume{42}
\ArticleNo{23}
\usepackage{layout}
\usepackage{graphicx}
\usepackage{subcaption}
\usepackage{booktabs}

\usepackage{colortbl}

\newcommand{\remove}[1]{}

\graphicspath{./}

\usepackage{complexity}
\usepackage{todonotes}
\usepackage{stix}

\usepackage{mathtools}
\usepackage{amsmath}

\newcounter{subcaprow}
\newcommand{\startsubrow}{\setcounter{subcaprow}{\value{linenumber}}}
\newcommand{\samesubrow}{\setcounter{linenumber}{\value{subcaprow}}}

\begin{document}

\maketitle

\begin{abstract}
A planar graph is area-universal if it can be embedded in the plane  with straight-line-segments as edges and no crossings so that each face has a prespecified area, for any face-area assignment.
It is known that some classes of planar graphs are area universal (e.g., planar 3-trees), while others are not (e.g., Eulerian triangulations with more than 4 vertices). 
It has been conjectured that all quadrangulations are area-universal and this has manually been verified up to $13$ vertices.
We employ a novel strategy of applying area-universality-preserving edge contractions to transform quadrangulations into partial plane 3-trees and extend the known bound up to 25 vertices using computer-aided verification.
Certificates, in the form of interactive visual proofs for each of the millions of these quadrangulations, are also provided on a dedicated webpage\footnote{The website containing all visual proofs can be found here: \href{http://131.159.130.10/}{http://131.159.130.10/}}.
\end{abstract}

\section{Introduction}
A \textit{plane} graph is a planar graph with a fixed rotations system and therefore with fixed set of faces $F$. 
For a given a plane graph $G = (V,E)$ with faces $F = \{f_1, \dots, f_k\}$ and an area assignment $\alpha: F \rightarrow \mathbb{R}^{+}_0$, a straight-line drawing $\Gamma$ of $G$ in the plane \emph{realizes} $\phi$ if every face $f_i$ has area $\alpha(f_i)$.
A plane graph is \textit{area-universal} if every possible area assignment can be realized.
We call a planar graph area-universal if all of its planar embeddings, i.e. its associated plane graphs, are area-universal.

\begin{figure}[h]
	\centering
	\includegraphics[width=0.7\linewidth]{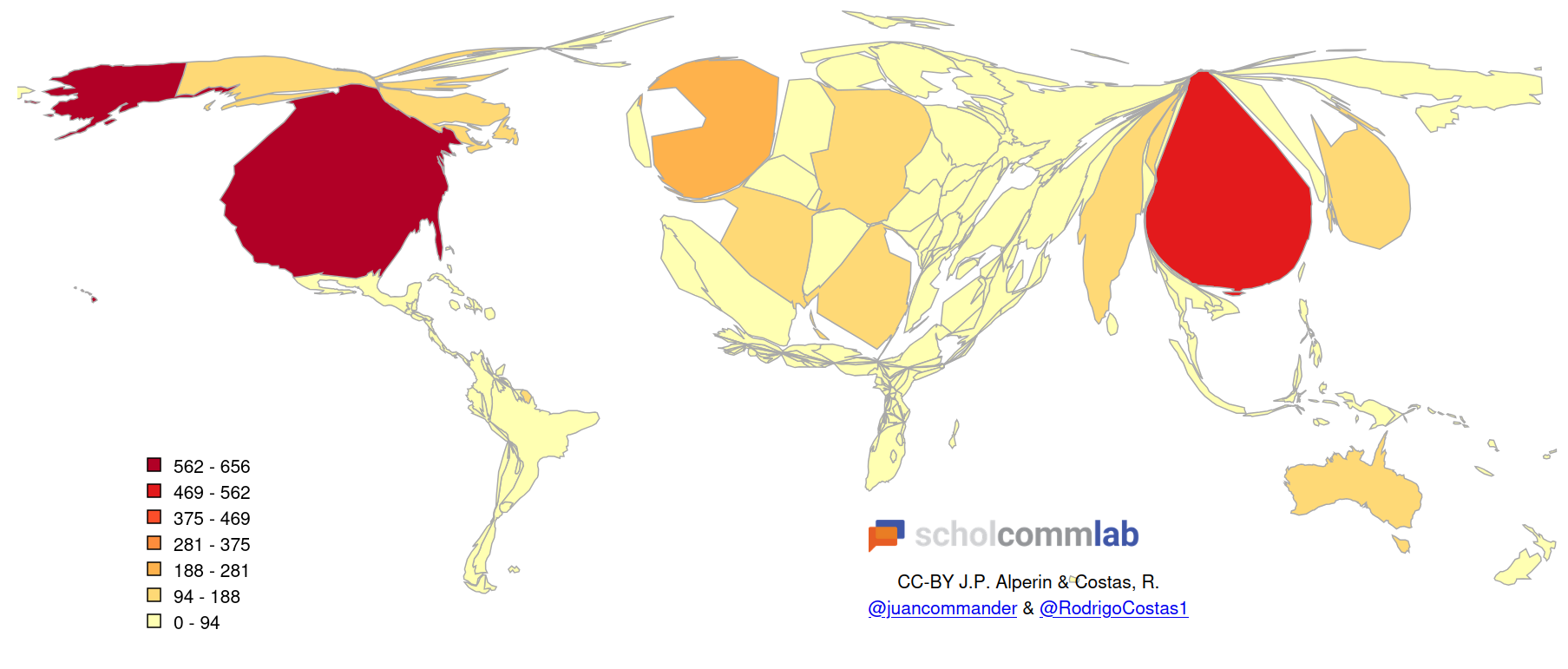}
	\caption{Cartogram of the research output per country of origin of the authors~\cite{alperin_costas_cartogram}.}
	\label{cartogram}
\end{figure}

The study of area-universality of graphs is motivated in geo-visualization.
In geo-visualization, one often aims to illustrate data like population, GDP, election results and in the recent past COVID-19 cases associated with regions of a map (like countries or states).
Figure~\ref{cartogram} is a cartogram in which each country has area proportional to the number of research publications with at least one author from that country. 
Besides Choropleth maps and data-visualization techniques like bar- and pie-charts drawn on top of a map, a popular method of visualization, which utilizes area as a direct visual encoding of the associated data are cartograms or a value-by-area diagram which draw regions such that their size is proportional to the associated data point.
Cartograms date back to at least the 19th century: a cartogram that captures the results of the German elections in 1903 was referenced by Haack and Wiechel~\cite{haack1903kartogramm}.
Various types of cartograms have been investigated; we refer to a survey on the computation of cartograms~\cite{10.1111/cgf.12932}.

One specific type of cartogram, which is also called a rubber sheet map, imagines the map drawn on an elastic surface which is stretched and distorted until all regions are appropriately sized.
If the map borders are given as set of polylines inducing a subdivision of the plane, it can easily be interpreted as a plane drawing of a graph whose vertices are the corners of the polyline, whose edges are the straight-line segments between them and whose countries are the faces of the graph.
The question if any given data-set for the map can be realized in a rubber-sheet map then becomes the question if this associated drawing in the plane is area-universal.

The exact computational complexity of deciding if a given graph is area-universal is so far undecided.
In fact, the question has a double quantified nature (does there \emph{exist} a drawing \emph{for all} possible area assignments) that makes it a rare natural candidate to be complete for a class beyond \NP\ and even $\exists\mathbb{R}$; specifically area-universality has been shown to be contained and conjectured to be complete for the class $\forall\exists\mathbb{R}$~\cite{10.1007/s00454-022-00381-0}. 

\begin{figure}
	\centering
    \startsubrow
	\begin{subfigure}[b]{0.45\textwidth}
		\centering
		\includegraphics[page=1]{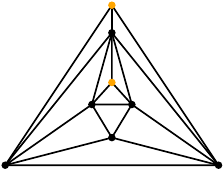}
		\subcaption{Equiareal plane graph.}
		\label{fig:first}
	\end{subfigure}
	\quad
	\begin{subfigure}[b]{0.45\textwidth}
		\centering
		\includegraphics[page=2]{figures/equiareal.pdf}
        \samesubrow
		\subcaption{Non-equiareal plane graph.}
		\label{fig:second}
	\end{subfigure}
	\caption{Equiareality is a property of plane graphs (adapted from Kleist \cite{kleist2018planar} Fig. 6.6). The two plane graphs in (a) and (b) are isomorphic, however only the plane graph in (a) is equiareal.}
	\label{equiareality-plane}
\end{figure}

A natural abstract problem arising from cartograms is: for which (class of) plane graphs and area assignments is there a realizing drawing? An example of this is the study of equiareal graphs, which are plane graphs that can be drawn with equal areas for all inner faces, i.e., where $\alpha(f) = 1$ for all faces $f \in F$.
The study of equiareality was initiated by Ringel~\cite{ringel1990equiareal}, who showed that not all plane graphs are equiareal. In particular, Ringel proved that the octahedron graph is not equiareal and conjectured that all plane cubic graphs are equiareal, which was later proven by Thomassen~\cite{thomassen1992plane}. Kleist~\cite{kleist2018planar} showed that equiareality is a property of plane graphs, not planar graphs, i.e., there are graphs with two different associated plane graphs, one of which is area-universal and the other one is not.
This is illustrated in Figure~\ref{equiareality-plane}.

It was shown by Biedl and
Velázquez~\cite{biedl2013drawing} that all plane 3-trees, also known as \textit{stacked triangulations} or \textit{Apollonian networks}, are area-universal.
Kleist~\cite{kleist2018planar} presents a number of results on graph classes that are or are not area-universal.
This includes that no plane Eulerian triangulation --- in particular the octahedron --- with at least four vertices is area-universal~\cite{Kleist_2018_jocg}.
Beyond plane Eulerian triangulations, which are 4-connected, there are also 5-connected graphs that are not area-universal, specifically, the icosahedron graph~\cite{Kleist_2018_jocg}.
On the positive side, odd accordion graphs (which are triangulations)~\cite{10.1007/978-3-030-04414-5_23}, 3-degenerate near-triangulations, the pseudo-double wheels, the generalized stacked pseudo-double wheels, double stacking graphs (we refer to Kleist's thesis~\cite{kleist2018planar} for the specific definitions of these graph classes), and importantly 2-degenerate quadrangulation~\cite{kleist2016drawing,Kleist_2018_jocg}
are proven to be area-universal.
Kleist's proofs use so called p-orders (special vertex orders)~\cite{10.1007/978-3-030-04414-5_23}.
If a triangulation has such an order, verifying that the triangulation is area-universal can actually be done by finding a real root of a univariate polynomial.

Kleist~\cite{kleist2018planar} also shows that a non-area-universal minimal quadrangulations contains no vertex of degree 2.
Using a combination of the results above, Kleist~\cite{kleist2018planar,DBLP:journals/jgaa/EvansFKK21} exhaustively enumerates all small triangulations on at most 10 vertices and quadrangulations on at most 13 vertices. Specifically it is proven that some small triangulations are area-universal while others not (with one remaining undecided) and that all small quadrangulations are area-universal.
This second point is shown by either proving that the graphs are contained in an area-universal graph classes or are a subgraph of an area-universal graph, which directly implies area-universality~\cite{kleist2018planar}.
More general results on the area-universality of quadrangulations are sparse.
``Table cartograms'', i.e., $m \times n$ grids are also area-universal for all $m,n \geq 2$~\cite{evans2013table}.

Inspired by these existing results and methods, we investigate the following question, explicitly asked 
in ~\cite{DBLP:journals/jgaa/EvansFKK21}.
Are all quadrangulations area-universal?
The methods we employ are inspired by the existing (manual) verification done by Kleist on quadrangulations on up to 13 vertices.

\subparagraph{Contributions.}
In Section~\ref{sec:main_result}, we describe a computer aided verification approach to show that all plane quadrangulations up to and including 25 vertices are area-universal improving the previously known bound of 13.
The methods we use to do so are noteworthy also because they reduce the inherently geometric question of area-universality of a plane graph to a purely combinatorial question of being able to reduce a given graph via repeated application of an edge-contraction operation into a different area-universal graph.
We provide a webpage on which every plane quadrangulation on $n\leq 25$ vertices with minimum degree $3$ can be queried for a visual proof of its area-universality. A  video shows how and why this works: \href{https://youtu.be/zaHD2xt-_iM}{\url{https://youtu.be/zaHD2xt-_iM}}.
Our method fails to prove area-universality for at least one instance with 26 vertices.
However our approach is based on a sufficient but not necessary criteria and that does not prove non-area-universality.
In Section~\ref{sec:counter} we consider this 26-vertex instance, provide a proof why our approach cannot resolve it, and prove its area-universality with a different manual strategy.
The manual strategy makes use of a specific geometric property of the drawings in contrast to our automated verification approach.
We close with a summary and a discussion of further research directions in Section~\ref{sec:conclusion}.

\remove{For example, Kleist~\cite{kleist2018planar} demonstrated the effectiveness of checking all 01-area assignments for verifying non-area-universality. However, she also showed that this method can fail to prove area-universality. See Figure~\ref{01}.
\begin{figure}
	\centering
	\includegraphics[page=18,width=0.5\linewidth]{figures/fig.pdf}
	\caption{Heinrich~\cite{heinrich2018ansatze} showed using computer search that all 01-area assignments are realizable. However, Kleist~\cite{kleist2018planar} showed that if $\alpha=2\beta$, it is not realizable.}
	\label{01}
\end{figure}
Hence, it may also be worth to ask which non-area-universal plane graphs realize all of their 01-area assignments.}

\section{Preliminaries}\label{sec:prelims}
A graph $G = (V, E)$ is a tuple of a set of vertices $V$ and a set of edges $E \subset V\times V$.
We will only consider graphs that are finite, undirected, and simple, i.e., they contain neither loops nor parallel edges.
The \emph{neighborhood} of a vertex $v \in V$ is denoted by $N_G(v)$ and we will omit the subscript if the graph is clear from context.
The \emph{degree} of a vertex $v$ is $\delta(v) = \vert N(v)\vert$ and the minimum degree $\Delta_G$ of a graph $G$ is defined as $\Delta_G = \min_{v\in V} \delta(v)$.
We will again omit the subscript if it is clear from context.
An \emph{edge contraction} of an edge $e = uv, u,v \in V$ in $G$ is an operation that yields a new graph $G' = ((V\setminus \{u,v\}) \cup \{x\}, (E\setminus e) \cup \{xy\vert y\in N_G(u)\cup N_G(v)\})$.
We will also say that \emph{$u$ is contracted into $v$} (or equivalently the other way around).
\begin{figure}[tbp]
    \centering
    \startsubrow
    \begin{subfigure}[t]{.3\linewidth}
        \centering
        \includegraphics[page=1]{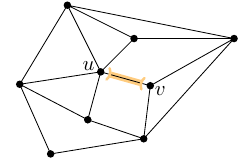}
        \subcaption[t]{Face-maintaining contraction}
    \end{subfigure}
    \hfill
    \begin{subfigure}[t]{.3\linewidth}
        \centering
        \includegraphics[page=2]{figures/fmec.pdf}
        \samesubrow
        \subcaption[t]{Result of contraction}
    \end{subfigure}
    \hfill
    \begin{subfigure}[t]{.3\linewidth}
        \centering
        \includegraphics[page=3]{figures/fmec.pdf}
        \samesubrow
        \subcaption[t]{Not face-maintaining}
    \end{subfigure}
    \caption{An example of edge contractions. Contracting $uv$ in (a) yields the graph in (b), where the yellow vertex $x$ indicates the result of the edge contraction. This contraction is face-maintaining. However contracting $yz$ in (c) would collapse the face $xyz$ and is therefore not face-maintaining.}
    \label{fig:fmec}
\end{figure}
A \emph{face-maintaining edge contraction} in a graph $G$ is the contraction of an edge $e$ that does not collapse any cycle, i.e., the edge is not part of a 3-cycle (see Figure~\ref{fig:fmec} for an example).
There is a one-to-one correspondence between the faces of $G$ and $G'$.

An \emph{embedding} of a graph fixes a clockwise order of the neighborhood of every vertex.
A \emph{plane} graph $G$ is a graph plus an embedding.
A \emph{drawing} maps every vertex to a point in the plane and every edge $e=uv$ to a Jordan arc in the plane that starts at $u$ and ends at $v$.
We call a drawing \emph{straight-line} if the Jordan arc is a line segment and \emph{plane} if not two Jordan arcs share an internal point.
Note that every drawing induces an embedding of a graph.
The inverse is of course not true, but we consider two drawings combinatorially equivalent if they induce the same embedding and choose the same face as the outer face.
A class of combinatorially equivalent drawings is induced by a plane graph plus a choice for the outer face.
Note that in this paper, ``degenerate'' with edges of length zero and vertices which are contained in edges to which they are not an endpoint are considered.

\subsection{Area-Universality}
A drawing $\Gamma$ with a set of faces $F$ is \emph{area-universal} if for every $\alpha: F \rightarrow \mathbb{R}^{+}_0$ there is a straight-line drawing $\Gamma'$ (with the same face set) that is combinatorially equivalent to $\Gamma$ and every face $f\in F$ has area $\alpha(f)$ in $\Gamma'$.
We say that $\Gamma'$ \emph{realizes} $\phi$.
A plane graph is \emph{area-universal} if for every choice of outer face the induced set of plane straight-line drawings is area-universal.
A graph is \emph{area-universal} if all of its associated plane graphs are area-universal.

\subsection{The class of \texorpdfstring{$3$-Trees}{3-Trees}}
A \emph{3-tree} is a graph that can be constructed from a $K_3$, i.e., a complete graph on 3 vertices, via repeated insertion of a vertex that is adjacent exactly to all vertices of an induced $K_3$ subgraph~\cite{DBLP:journals/combinatorics/Gainer-Dewar12}.
If the resulting graph has a plane drawing, the graph together with the embedding induced by the plane drawing is called a \emph{plane 3-tree} and if it is a (not necessarily induced) subgraph of a plane 3-tree, it is a \emph{partial plane 3-tree}.
Since plane 3-trees have been shown to be area-universal~\cite{biedl2013drawing} and area-universality is a hereditary\footnote{induced- and not-induced-hereditary} property, partial plane 3-trees are also area-universal.

It is worth noting that partial 3-trees are also exactly the plane graphs with treewidth at most 3~\cite{bodlaender1998partial} and that they can be characterized using exactly two forbidden minors; the second statement follows from the fact that there are four forbidden minors characterizing 3-trees~\cite{arnborg1990forbidden}, only two of which are planar: the octahedron and the pentagonal prism.
We can strengthen the second statement further and while we are not using the characterization via forbidden minors explicitly, the strengthened result might be of independent interest and is therefore presented here.

The graphs that we consider are the result of face-maintaining edge contractions in quadrangulations.
We can show that the graph class that forms the intersection of these graphs and partial plane 3-trees can be characterized through a single forbidden minor: the octahedron.

\begin{proposition}\label{octahedron-only}
A 2-connected planar graph $G$ whose faces are at most of size 4 that contains a pentagonal prism as a minor also contains an octahedron minor.
\end{proposition}
\begin{proof}

\begin{figure}
    \centering
    \startsubrow
    \begin{subfigure}[t]{.28\linewidth}
        \centering
        \includegraphics[page=1]{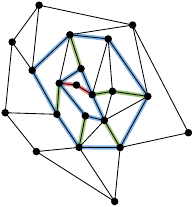}
        \subcaption[t]{Pentagonal prism subgraph}
        \label{fig:octahedron_minor_a}
    \end{subfigure}
    \hfill
    \begin{subfigure}[t]{.28\linewidth}
        \centering
        \includegraphics[page=2]{figures/octahedron_minor.pdf}
        \samesubrow
        \subcaption[t]{Pentagonal prism minor}
        \label{fig:octahedron_minor_b}
    \end{subfigure}
    \hfill
    \begin{subfigure}[t]{.2\linewidth}
        \centering
        \includegraphics[page=3]{figures/octahedron_minor.pdf}
        \samesubrow
        \subcaption[t]{Pentagonal prism}
        \label{fig:octahedron_minor_c}
    \end{subfigure}
    \hfill
    \begin{subfigure}[t]{.2\linewidth}
        \centering
        \includegraphics[page=4]{figures/octahedron_minor.pdf}
        \samesubrow
        \subcaption[t]{Octahedron}
        \label{fig:octahedron_minor_d}
    \end{subfigure}
    \caption{A 2-connected graph with face size at most 4 with a subdivision of a pentagonal prism that contains at least one chord (red) as a subgraph (a) and therefore as a minor (b). The pentagonal prism with a chord in one of the faces of size 5 (c) contains an octahedron minor (d).}
    \label{fig:octahedron_minor}
\end{figure}

If $G$ has $H$ as a minor and $H$ has maximum degree 3, then $G$ must have a subdivision of
$H$ as a subgraph~\cite[Proposition~1.7.3]{diestel2024basics}.
Since the pentagonal prism has maximum degree 3, $G$ must contain a subdivision $H$ of pentagonal prism as its subgraph (see Figure~\ref{fig:octahedron_minor_a} for an example).
We can contract the appropriate edges in $G$, s.t., $H$ is a subgraph of $G$ (Figure~\ref{fig:octahedron_minor_b}).

Because all faces are of size at most 4, $G$ has to contain a chord (or a path that is contractable to a chord) in the inner face of size 5 of $H$.
Therefore the graph of Figure~\ref{fig:octahedron_minor_c} is a subgraph of $G$ (after appropriate edge contraction).

Now note that a pentagonal prism with an extra edge inside one of its pentagonal faces has an octahedron minor, which can be obtained by contracting a specific set of four independent edges (the four edges highlighted in yellow in the Figure~\ref{fig:octahedron_minor_d}).
Therefore the proposition statement follows.
\end{proof}

\section{Quadrangulations on up to 25 Vertices are Area-Universal}\label{sec:main_result}
\begin{figure}
    \centering
    \startsubrow
    \begin{subfigure}[t]{.3\linewidth}
        \centering
        \includegraphics[width=0.9\linewidth,page=1]{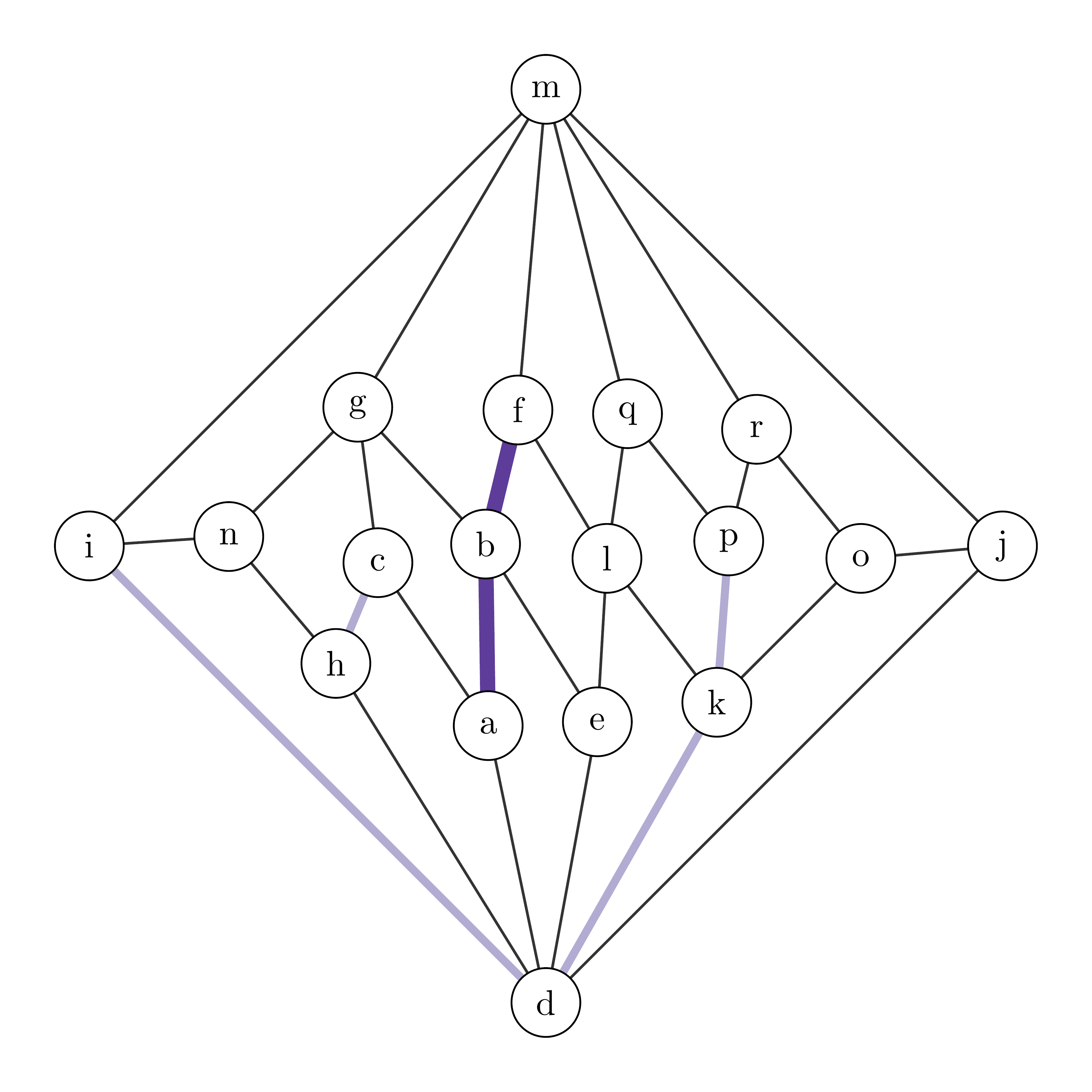}
        \subcaption[t]{Contraction}
    \end{subfigure}
    \hfill
    \begin{subfigure}[t]{.3\linewidth}
        \centering
        \includegraphics[width=0.9\linewidth,page=3]{figures/webpage/animate_large_nodes.pdf}
        \samesubrow
        \subcaption[t]{Contraction}
    \end{subfigure}
    \hfill
    \begin{subfigure}[t]{.3\linewidth}
        \centering
        \includegraphics[width=0.9\linewidth,page=4]{figures/webpage/animate_large_nodes.pdf}
        \samesubrow
        \subcaption[t]{Contraction}
    \end{subfigure}
    
    \startsubrow
    \begin{subfigure}[t]{.3\linewidth}
        \centering
        \includegraphics[width=0.9\linewidth,page=5]{figures/webpage/animate_large_nodes.pdf}
        \subcaption[t]{Contraction}
    \end{subfigure}
    \hfill
    \begin{subfigure}[t]{.3\linewidth}
        \centering
        \includegraphics[width=0.9\linewidth,page=7]{figures/webpage/animate_large_nodes.pdf}
        \samesubrow
        \subcaption[t]{Contracted graph}
    \end{subfigure}
    \hfill
    \begin{subfigure}[t]{.3\linewidth}
        \centering
        \includegraphics[width=0.9\linewidth,page=8]{figures/webpage/animate_large_nodes.pdf}
        \samesubrow
        \subcaption[t]{Deletion}
    \end{subfigure}
    
    \startsubrow
    \begin{subfigure}[t]{.3\linewidth}
        \centering
        \includegraphics[width=0.9\linewidth,page=9]{figures/webpage/animate_large_nodes.pdf}
        \subcaption[t]{Deletion + edge insertion}
    \end{subfigure}
    \hfill
    \begin{subfigure}[t]{.3\linewidth}
        \centering
        \includegraphics[width=0.9\linewidth,page=10]{figures/webpage/animate_large_nodes.pdf}
        \samesubrow
        \subcaption[t]{Deletion + edge insertion}
    \end{subfigure}
    \hfill
    \begin{subfigure}[t]{.3\linewidth}
        \centering
        \includegraphics[width=0.9\linewidth,page=11]{figures/webpage/animate_large_nodes.pdf}
        \samesubrow
        \subcaption[t]{Deletion}
    \end{subfigure}
    
    \startsubrow
    \begin{subfigure}[t]{.3\linewidth}
        \centering
        \includegraphics[width=0.9\linewidth,page=12]{figures/webpage/animate_large_nodes.pdf}
        \subcaption[t]{Deletion}
    \end{subfigure}
    \hfill
    \begin{subfigure}[t]{.3\linewidth}
        \centering
        \includegraphics[width=0.9\linewidth,page=13]{figures/webpage/animate_large_nodes.pdf}
        \samesubrow
        \subcaption[t]{Deletion}
    \end{subfigure}
    \hfill
    \begin{subfigure}[t]{.3\linewidth}
        \centering
        \includegraphics[width=0.9\linewidth,page=14]{figures/webpage/animate_large_nodes.pdf}
        \samesubrow
        \subcaption[t]{Deletion + edge insertion}
    \end{subfigure}
    
    \startsubrow
    \begin{subfigure}[t]{.3\linewidth}
        \centering
        \includegraphics[width=0.9\linewidth,page=15]{figures/webpage/animate_large_nodes.pdf}
        \subcaption[t]{Deletion}
    \end{subfigure}
    \hfill
    \begin{subfigure}[t]{.3\linewidth}
        \centering
        \includegraphics[width=0.9\linewidth,page=16]{figures/webpage/animate_large_nodes.pdf}
        \samesubrow
        \subcaption[t]{Deletion}
    \end{subfigure}
    \hfill
    \begin{subfigure}[t]{.3\linewidth}
        \centering
        \includegraphics[width=0.9\linewidth,page=17]{figures/webpage/animate_large_nodes.pdf}
        \samesubrow
        \subcaption[t]{Resulting $K_3$}
    \end{subfigure}
    
    \caption{An example of our proof strategy on the quadrangulation \#502 on 18 vertices. The figures are shown in slight adaption as they can be found on the webpage. Edge contractions (a-d) result in a plane graph (e) which is proven to be a partial plane 3-tree via vertex-deletions plus addition of a clique on the neighborhood of the removed vertex (f-n) until we reach a $K_3$ (o).}
    \label{fig:automated_example}
\end{figure}

We aim to verify that all quadrangulations on at most 25 vertices are area-universal.
To do so we set up a Computer-aided verification approach that, on a high level, enumerates all quadrangulations for a fixed number of vertices and employs a sequence of contraction operations to transform a quadrangulation into a subgraph of a graph class that is known to be area-universal.
The high-level overview of our method (of which an example is shown in Figure~\ref{fig:automated_example}) is as follows
\begin{enumerate}
    \item For a given $n$, enumerate all plane quadrangulations on $n$ vertices with minimum degree $>2$ (see Table~\ref{tab:quad_numbers} for the relevant number of quadrangulations),
    \item for each plane quadrangulation, enumerate all maximal sequences of edge contractions that do not collapse a face (see further down in this section for a formal definition), and
    \item for one such maximal sequence, prove that the resulting graph is a partial plane 3-tree by repeatedly identifying a vertex $v$ of degree $\leq 3$ with neighborhood $N(v)$, removing it and adding a complete graph on $N(v)$ until only a $K_3$ remains.
    If such a sequence is found we break and continue with the next quadrangulation in step 1.; if no such sequence exists, we terminate and output \texttt{FALSE}.
    \item If the enumeration of all quadrangulations on $n$ vertices successfully completes without outputting \texttt{FALSE}, we instead output \texttt{TRUE}.
\end{enumerate}

In the remainder of this section, we describe these steps in detail and provide the necessary arguments why a successful exhaustive application of the steps outlined above (i.e., outputting \texttt{TRUE}) is sufficient to prove that all quadrangulations on $n$ vertices are area-universal.
Note that the inverse however is not true, i.e., outputting \texttt{FALSE} for a given plane quadrangulation $Q$, does not prove that $Q$ is not area-universal.
In fact, our method does indeed fail for an instance on $26$ vertices, which is nevertheless still area-universal; we refer to Section~\ref{sec:counter} for details on this instance.

\subparagraph{Enumeration of Quadrangulations.}
We use plantri~\cite{plantri} (which is based on theoretical work on generating graphs~\cite{brinkmann2005generation,BrinkmannMcKay2007}) to enumerate all possible plane quadrangulations on $n$ vertices.
The number of enumerated quadrangulations is captured by the OEIS sequence A113201 ``Number of isomorphism classes of simple quadrangulations of the sphere having n vertices and n-2 faces, with orientation-reversing isomorphisms permitted;'' the relevant counts are listed in Table~\ref{tab:quad_numbers}.
Note that we only have to consider quadrangulation with a minimum degree $\Delta>2$, since, if there exists a non-area-universal quadrangulation on, then there also exists a non-area-universal quadrangulation with maximum degree $\Delta>2$~\cite[Observation~4.12]{kleist2018planar}.

Therefore we filter all instances provided by plantri if their minimum degree is lower than 3.
The quadrangulations are given as an adjacency list in radially sorted order for every vertex.

It is also important to note that, we will consider isomorphic graphs with different embeddings as different instance, but we will consider two plane graphs with the same embedding but a different choice of outer face as the same instance.
The reasons for this is that our method of reducing a graph to a partial plane 3-tree is purely combinatorial and not dependent on the choice of outer face.
In other words, if a plane graph graph $G$ can be turned into a partial plane 3-tree via face-maintaining edge contractions, then this can be done for every choice of outer face of $G$.

\newcommand{\grayrow}[3]{\textcolor{black}{#1} & \textcolor{black}{#2} & \textcolor{black}{#3}}
\newcommand{\shadedrow}[3]{\cellcolor{black!10}#1 & \cellcolor{black!10}#2 & \cellcolor{black!10}#3}

\begin{table}[ht]
\centering
\caption{Total number of quadrangulations on $n$ vertices and those that have minimum degree $\Delta > 2$. the instances we verified with our computational approach are highlighted with a gray backdrop. The total number of verified instances is 3539245.}\label{tab:quad_numbers}
\begin{tabular}{r r r | @{\hspace{1.5em}} r r r | @{\hspace{1.5em}} r r r}
\toprule
$n$ & total & $\Delta > 2$ & $n$ & total & $\Delta > 2$ & $n$ & total & $\Delta > 2$ \\
\midrule
\grayrow{4}{1}{0}    & \grayrow{12}{803}{3}         & \shadedrow{20}{326258544}{5146} \\
\grayrow{5}{1}{0}    & \grayrow{13}{3378}{3}      & \shadedrow{21}{1815910231}{16966} \\
\grayrow{6}{2}{0}    & \shadedrow{14}{15882}{12}    & \shadedrow{22}{10213424233}{58782} \\
\grayrow{7}{3}{0}    & \shadedrow{15}{77185}{19}    & \shadedrow{23}{57974895671}{203269} \\
\grayrow{8}{9}{1}    & \shadedrow{16}{393075}{64}   & \shadedrow{24}{331820721234}{716607} \\
\grayrow{9}{18}{0}   & \shadedrow{17}{2049974}{155} & \shadedrow{25}{1913429250439}{2536201} \\
\grayrow{10}{62}{1}  & \shadedrow{18}{10938182}{510}  & \grayrow{26}{11109119321058}{9062402} \\
\grayrow{11}{198}{1} & \shadedrow{19}{59312272}{1514} & \grayrow{27}{64901418126997}{32533568} \\
\bottomrule
\end{tabular}
\end{table}

\subparagraph{Face-maintaining Edge Contractions.}
Our method of proving a single plane graph to be area-universal involves turning it into a graph that is known to be area-universal via repeated application of an operation whose inverse preserves area-universality.
Specifically, for every one of the enumerated quadrangulations we enumerate all possible sequences of {face-maintaining edge contractions}.
As a result in the resulting graph all cycles have at least length 3.
In particular, this means all faces have at least 3 edges as well.
A previous result guarantees that inverting face-maintaining edge contractions preserves area universality.

\begin{lemma}[Kleist \cite{kleist2018planar}]\label{face-maintainingAU}
Let $G$ be a plane graph that can be transformed into an area-universal plane graph $G'$ by performing face-maintaining edge contractions. Then $G$ is area-universal.
\end{lemma}

This result suggest a useful conjecture.

\begin{conjecture}\label{conj:false_conj}
All quadrangulations of minimum degree 3 can be transformed into a partial planar 3-tree by performing face-maintaining edge contractions.
\end{conjecture}

If the conjecture above were true, then Lemma~\ref{face-maintainingAU} (and the existing result of Kleist that we can restrict our search on graph with minimum degree 3~\cite[Observation~4.12]{kleist2018planar}) would imply that all quadrangulations are area-universal.
In the remainder of this section we prove that the conjecture holds for quadrangulations up to 25 vertices.
However we will see in Section~\ref{sec:counter} that the conjecture is incorrect for a graph on 26 vertices.
The exhaustive enumeration of this section proves that Conjecture~\ref{conj:false_conj} is true for all graph up to 25 vertices.

To show that a sequence of face-maintaining edge-contractions exists, we enumerate all possible sets of valid edge contractions.
This is done by ordering all edges, and branching on the decision to contract or not contract an edge.
By Lemma~\ref{face-maintainingAU}, if we arrive at a graph that is area-universal, than the graph we started with was area-universal too.
To reduce the number of resulting graphs, which need to be checked for area-universality, we only consider graphs that are the result of a maximal set of edge contractions, i.e., graphs that do not contain an edge that could be a valid target of a face-maintaining edge contraction.

Of course if we arrive at a provably area-universal graph, than the original graph was area-universal too.
It remains to show that we will not ``miss'' an area-universal graph.
This would happen if all graphs that are the result of a maximal sequence of contractions are not area-universal while the original graph (and possible intermediary graphs) were.
In other words, it is sufficient to find a maximal sequence that results in an area-universal graph (and as we will show it is in fact sufficient to prove area-universality for all plane quadrangulations on 25 vertices), but it is not proven to be necessary.

\subparagraph{Verification of Partial Planar 3-Trees.}
For any given plane quadrangulation, the previous step has produced a set of maximally face-maintaining edge contracted graphs.
We now need to verify that at least one of these graphs is in fact area-universal.
This can be done by proving that the graph is part of any number of known area-universal graph classes.
We will aim to prove that the graphs are partial plane 3-trees.

Considering the characterizations of partial plane 3-trees discussed in Section~\ref{sec:prelims}, there are a number of options to proceed with the verification that any given graph $G$ that is the result of a maximal sequence of face-maintaining edge contractions is a partial plane 3-tree.
One can apply an existing linear time algorithm~\cite{5ab8036537a4460e8eb1d8627b51fd12} to check if the treewidth of $G$ is at most $3$.
An important consideration here is that this algorithm, while asymptotically linear, is not guaranteed to be actually fast due to large coefficients.
A second option would be to employ existing algorithms for fast minor checking in planar graphs~\cite{1888935.1888948} to check for the absence of an octahedron as a minor (which is sufficient due to Proposition~\ref{octahedron-only}).

We instead implemented a third option that directly uses the definition of partial plane 3-trees.
For this we use the following operation.

\begin{definition}
    Given a plane graph $G = (V, E)$, let $v$ be a vertex of $G$ with $\delta(v) \leq 3$. A $\trianglecdot$-operation yields a graph without $v$ plus a clique on the neighborhood of $v$ in $G$.
    Specifically for a vertex $v$ we will write $G \xrightarrow[v]{\trianglecdot} G' = (V\setminus{v}, E \cup \{uu' \vert u, u' \in N(v)\})$. 
\end{definition}

Let $V = \{v_1. v_2. \dots, v_k\}$ be a set of vertices.
For a sequence 
$G_0 \xrightarrow[v_1]{\trianglecdot} G_1 \xrightarrow[v_2]{\trianglecdot} \dots \xrightarrow[v_k]{\trianglecdot} G_k$ we will write $G_0 \xrightarrow[V]{\trianglecdot} G_k$ and $\whiteinwhitetriangle(G)$ for the set that contains any graph which is the result of a maximal sequence of $\trianglecdot$-operations applied to a given graph $G$.
If $K_3 \in \whiteinwhitetriangle(G)$, we say that $G$ is $\trianglecdot$-reducible.

\begin{lemma}\label{lem:reducible}
    A graph that is $\trianglecdot$-reducible is a plane partial $3$-tree.
\end{lemma}
\begin{proof}
    Assume $G$ is $\trianglecdot$-reducible.
    Then there is a sequence $S = G \xrightarrow[V]{\trianglecdot} K_3$ of $\trianglecdot$-operations resulting eventually in a $K_3$.
    Let $E$ be the set of edges that is added during $S$ and let $G'$ be the graph obtained by adding all edges of $E$ to $G$.
    Removing all vertices in $V$ in the order of $S$ now always removes vertices whose neighbors form a clique (at the time of removal).
    Therefore inverting this order yields a construction sequence of $G'$ starting from $K_3$.
    It is easy to see that every graph constructed in this way is chordal and the largest clique in such a graph is of size 4, hence $G'$ is a partial 3-tree~\cite{bodlaender1998partial}.
    Since $G$ is a plane subgraph of $G'$ and partial 3-trees are closed under taking subgraphs, $G$ is a plane partial 3-tree.
\end{proof}

Note that the previous result is not yet sufficient, since for a given graph class $C$ plane subgraphs of a $C$-graph are not necessarily equivalent to subgraphs of plane $C$-graphs.
However to show that $G$ is a partial plane 3-trees (and therefore area-universal) we can use an existing result by Kratochvíl and Vaner about the relationship between partial plane 3-trees and plane partial 3-trees.

\begin{theorem}[Theorem 1 in~\cite{kratochvil2012note}]\label{Krat}
    Every $n$-vertex planar partial 3-tree $G$ with $n$ $\geq$ 3 is a spanning subgraph of a planar $n$-vertex 3-tree $G'$. Moreover, for any planar non-crossing drawing of $G$, the supergraph $G'$ can be constructed so that it has a planar non-crossing drawing that extends the one of $G$.
\end{theorem}

With this result recalled, we can state our result as an immediate consequence.

\begin{lemma}\label{lem:reducible_AU}
    If a plane graph is $\trianglecdot$-reducible then it is area-universal.
\end{lemma}
\begin{proof}
    By Lemma~\ref{lem:reducible} $G$ is a plane partial 3-tree.
    By Theorem~\ref{Krat} (Theorem 1 in~\cite{kratochvil2012note}) it is therefore a partial plane 3-tree and, via the result of Biedl and Velasquez~\cite{biedl2013drawing}, it is area-universal.
\end{proof}

\subparagraph{The Final Step.}
It remains to combine the presented observations into our central result, which forms the basis for our computational verification.

\begin{theorem}\label{thm:main_result}
    If a plane graph can be turned into a $\trianglecdot$-reducible graph via a sequence of face-maintaining edge-contractions then it is area-universal.
\end{theorem}
\begin{proof}
    The result follows immediately from combining Lemma~\ref{face-maintainingAU} and Lemma~\ref{lem:reducible_AU}.
\end{proof}

With Theorem~\ref{thm:main_result} established, we have the tools ready to describe our implementation with which we were able to prove over 3.5 million quadrangulations area-universal.
Our computational verification results are described in the next section.

\subsection{Computational  Results}\label{sec:computational}
\begin{figure}[!htbp]
    \centering
    \includegraphics[width=0.6\textwidth]{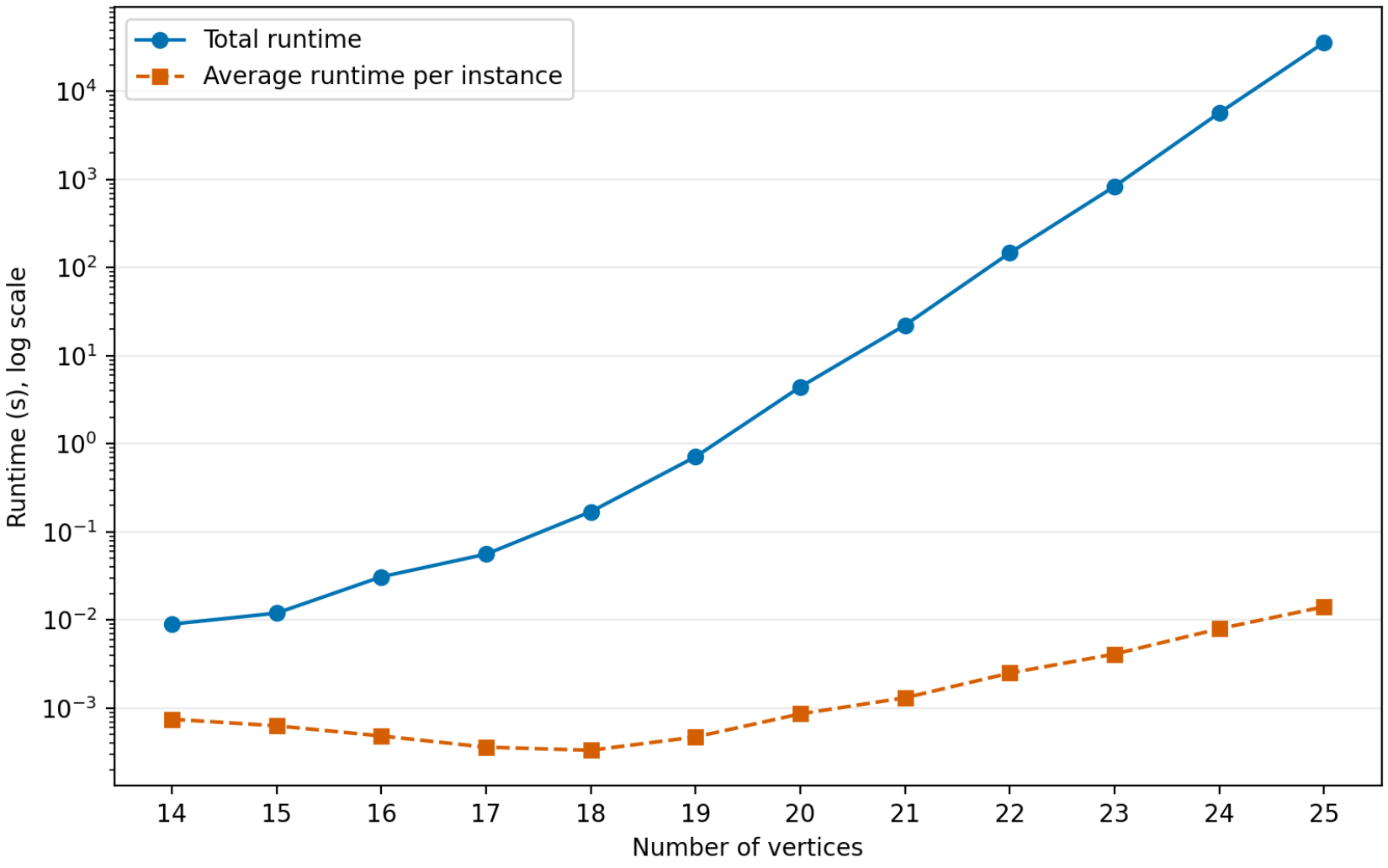}
    \caption{Runtime plots in log scale.}
    \label{fig:runtimes}
\end{figure}

We implemented our approach and ran it on a personal laptop Macbook Air with M1 chip (with clock speed 3.2GHz and 16GB of memory). The program was written in C++ and was ran sequentially; Figure~\ref{fig:runtimes} illustrates the total runtime for any $n \leq 25$ as well as the average runtime for a single quadrangulation on $n$ vertices.

We verified that, indeed, all plane quadrangulations on $n\leq 25$ vertices are area-universal.
Since we use computer-assisted methods, we want to provide certificate of correctness for human inspection. 
To this end we created a webpage\footnote{Website containing all visual proofs: \href{http://131.159.130.10/}{http://131.159.130.10/}}, which, for any given plane quadrangulation $Q$ on at most $25$ vertices with minimum degree $\Delta\geq 3$, provides a visual proof for its area-universality.
These visual proofs are designed in parallel to our verification method, i.e., we provide an initial drawing of $Q$, a step-by-step illustration of the face-maintaining edge contractions, and a similar step-by-step illustrations of the sequence of $\trianglecdot$-operations.

\section{The End of the Line for Face-Maintaining Edge Contractions}\label{sec:counter}
While our method successfully proved that quadrangulations on $\leq 25$ vertices are area-universal, there is at least one quadrangulation on $26$ vertices, which cannot be verified using our approach.
In this section, we describe this instance $Q_{26}$, show why no sequence of face-maintaining edge-contractions that turns $Q_{26}$ into a partial plane 3-tree can exists, and provide a proof that $Q_{26}$ is still area-universal using different manual machinery, which is a promising basis for further automated verification.

\begin{figure}
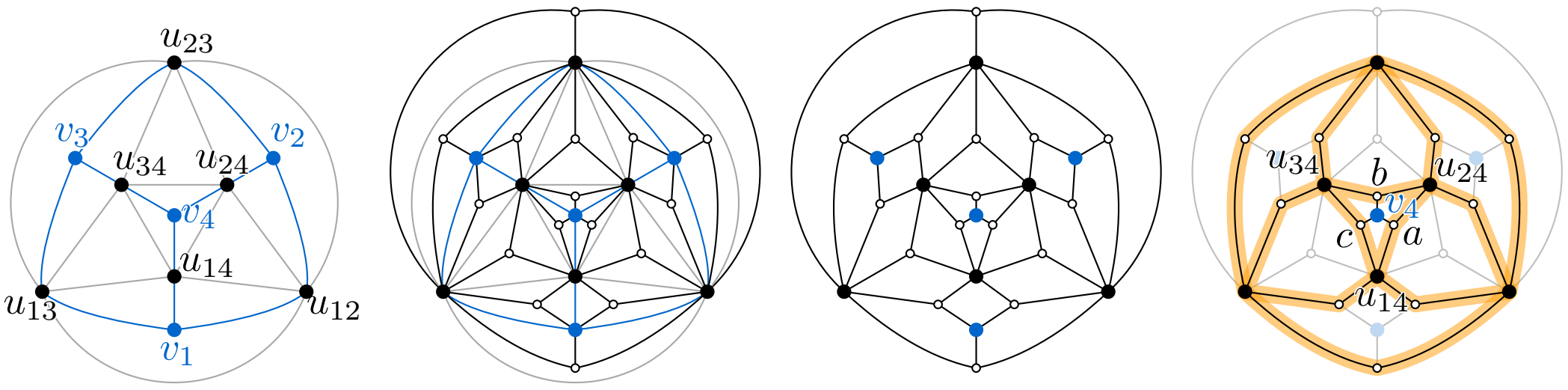

    \centering
    \startsubrow
    \begin{subfigure}[t]{.24\linewidth}
        \includegraphics[page=10]{figures/counter_example.pdf}
        \subcaption{Base graph}
        \label{fig:counter_construction_a}
    \end{subfigure}
    \hfill
    \begin{subfigure}[t]{.24\linewidth}
        \includegraphics[page=11]{figures/counter_example.pdf}
        \samesubrow
        \subcaption{Vertex addition}
        \label{fig:counter_construction_b}
    \end{subfigure}
    \hfill
    \begin{subfigure}[t]{.24\linewidth}
        \includegraphics[page=12]{figures/counter_example.pdf}
        \samesubrow
        \subcaption{Edge deletion}
        \label{fig:counter_construction_c}
    \end{subfigure}
    \hfill
    \begin{subfigure}[t]{.24\linewidth}
        \includegraphics[page=13]{figures/counter_example.pdf}
        \samesubrow
        \subcaption{Octahedron minor}
        \label{fig:counter_construction_d}
    \end{subfigure}
    \caption{The construction of $Q_{26}$ based on a $K_4$ plus an octahedron (a) by inserting vertices into triangular faces (b) and removing the original edges (c). The graph $Q_{26}$ has an octahedron minor.}
    \label{fig:counter_construction}
\end{figure}

The quadrangulation $Q_{26}$ is built on the basis of a $K_4$, with vertices $v_1, \ldots, v_4$.
We subdivide every edge $v_iv_j$ and call the subdivision vertex $u_{ij}$.
Let $G^T$ be the graph obtained after these subdivisions.
We now consider the octahedron $G^O$ induced by connecting two $u$ vertices of $G^T$ if they are incident to the same face.
Let $G = G^T \cup G^O$ with vertex set $V_G = \{v_i \vert 1\leq i\leq 4\} \cup \{u_{ij} \vert 1\leq i < j\leq 4, \}$ (also called \emph{black vertices}) and edge set $E_G$; note that $G$ is triangulated.

We use the specific embedding $\Gamma$ of $G$ shown in Figure~\ref{fig:counter_construction_a}, insert a vertex $x_f$ into every face $f$ of $\Gamma$ and connect this new vertex to the three corners of $f$ (see Figure~\ref{fig:counter_construction_b}).
Let $X$ be all the newly added vertices (also called \emph{white vertices}) and $E_X$ the newly added edges.
We obtain the final graph $Q_{26}$ by removing all original edges of $G$, i.e., $Q_{26} = \{V_G \cup X, E_X\}$, as shown in Figure~\ref{fig:counter_construction_c}.

\subsection{\texorpdfstring{$Q_{26}$}{Q26} as a Counter-Example for Face-Maintaining Edge Contractions}

The proof strategy we employed successfully on every plane quadrangulation in Section~\ref{sec:main_result} fails on $Q_{26}$.
Here we prove that it has to fail.

\begin{theorem}\label{thm:q28_no_contraction}
$Q_{26}$ cannot be transformed into a partial plane 3-tree by performing face-maintaining edge contractions.
\end{theorem}

\begin{proof}
Let $F$ be an arbitrary set of edges of $Q_{26}$ whose contraction is face-maintaining. Consider a plane graph $Q$ obtained from $Q_{26}$ by contracting all edges in $F$. We will show that $Q$ must have an octahedron minor, which is a forbidden minor for partial plane 3-trees. Note that $Q_{26}$ currently has an octahedron minor; see the highlighted edges in Figure~\ref{fig:counter_construction_d}.

For convenience, we will call the connected components of the subgraph of $Q_{26}$ induced by $F$
the \emph{contraction clusters}.
Recall that the white and black vertices form a bipartition of the vertices of $Q_{26}$.

Since each face of $\Gamma$ is a triangle, every white vertex has degree 3 by construction.
This means that any two of its incident edges share a face in $Q_{26}$. Thus each white vertex can only be incident to at most one edge of $F$, since contracting any two edges sharing a quadrilateral face will collapse the face. Then since $Q_{26}$ is bipartite, every
contraction cluster is a star with a single black center and white leaves (note that there might be only a single leaf).
In particular, distinct black vertices remain distinct after contracting all edges of $F$.

Consider, w.l.o.g., $v_4$ and let $a,b,c$ be the three white vertices given by the three faces incident to $v_4$ in $\Gamma$ (see Figure~\ref{fig:counter_construction_d}). %
The three paths $u_{14}-a-u_{24}, u_{24}-b-u_{34},u_{34}-c-u_{14}$ in $Q_{26}$ are part of the octahedron minor highlighted in Figure~\ref{fig:counter_construction_d}.
Consider the first path $u_{14}-a-u_{24}$.
When contracting $F$, if $a$ is contracted into $u_{14}$ or $u_{24}$, the image of the path $p-a-q$ under the contraction of $F$ is a single edge between
$p$ and $q$.
Since $p$ and $q$ are black vertices, they are never mapped to the same vertex by the contraction of $F$.
If no edge incident to $a$ is contracted, then the image of the path $p-a-q$ remains a two-edge path.
Finally, if $a$ is contracted to $v_4$, then the image of the path is a two-edge path with its internal vertex being $v_4$.

Because $v_4$ also has degree 3, any pair of incident edges of $v_4$ in $Q_{26}$ share a quadrilateral face. Hence, at most one of $a,b,c$ can be contracted into $v_4$.
Therefore the images of the three paths $u_{14}-a-u_{24}, u_{24}-b-u_{34},u_{34}-c-u_{14}$ must have pairwise disjoint interiors.

Repeating this argument for $v_1, v_2$ and $v_3$ shows that for each $i$, the three paths around $v_i$ have pairwise disjoint interiors.
It remains to show that the vertices in the path interiors from two different tetrahedron edges are also disjoint.
Suppose contracting $F$ does identify two vertices that are path interiors, say $a, a'$, from different corners. 
Then there must be a contraction cluster that contains both $a$ and $a'$. 
The path interior $a$ must have degree 3 since it is a white vertex.
Also, it is not contracted to either of its two neighbors along the path by the definition of path interior vertex, so it must be contracted to its neighboring corner black vertex. 
Since every contraction cluster is a star centered at a black vertex, this implies that the other path interior $a'$ is also contracted to the same corner. 
However, as we observed above, every corner vertex has degree 3, and thus at most one of its incident edges can be contracted, so this is a contradiction.
\end{proof}

\subsection{Area-Universality of Pseudo Partial Planar 3-Trees}

While, for a given graph $G$, a sequence of face-maintaining edge contractions that turns $G$ into a partial plane 3-tree is sufficient to prove that $G$ is area-universal, it is not necessary and as such, Theorem~\ref{thm:q28_no_contraction} is not proof that $Q_{26}$ is not area-universal.
Indeed, it is possible to apply face-maintaining edge contractions alongside a second (geometric) operation of aligning edges, such that, we obtain $Q_{26}$, a graph from a different class of area-universal graphs in the form of pseudo partial plane 3-trees.

Pseudo partial plane 3-trees are a class of trees that are defined using \emph{colinearity constraints}.
Specifically a colinearity constraint is a tuple of vertices $(v_1, \dots, v_k)$.
We say that a drawing of a plane graph \emph{fulfills} a colinearity constraint $(v_1, \dots, v_k)$ if the graph contains the edges $v_iv_{i+1}$ for all $1\leq i < k$ and the supporting line for all such edges is the same.
Note that, in contrast to partial plane 3-trees, this class of plane graphs needs to fulfill a specific geometric requirement.
For a given set $O$ of colinearity constraints, we say a plane graph $G$ is \emph{$O$-area-universal} if, for every assignment of weights to the faces of $G$ there is a drawing of $G$ that fulfills $O$.

\begin{figure}[tbp]
    \centering
    \includegraphics[page=1]{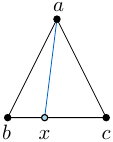}
    \caption{A slider $H$.}
    \label{slider}
\end{figure}

We will show that (similar to plane 3-trees) every pseudo partial plane 3-tree can be constructed from a $K_3$ via repeated application of one of three operations.
To do so we define a \emph{slider} as a plane graph $H$ on four vertices $a, b, c, x$ as shown in Figure~\ref{slider} that fulfills the colinearity constraint $(b, x, c)$.
The following observation follows immediately from the freedom to continuously slide $x$ from $b$ to $c$ in a drawing that fulfills the colinearity constraint and the Intermediate Value Theorem.
\begin{observation}\label{obs:slider-universality}
    $H$ is $(b, x, c)$-area-universal.
\end{observation}

\begin{figure}[tbp]
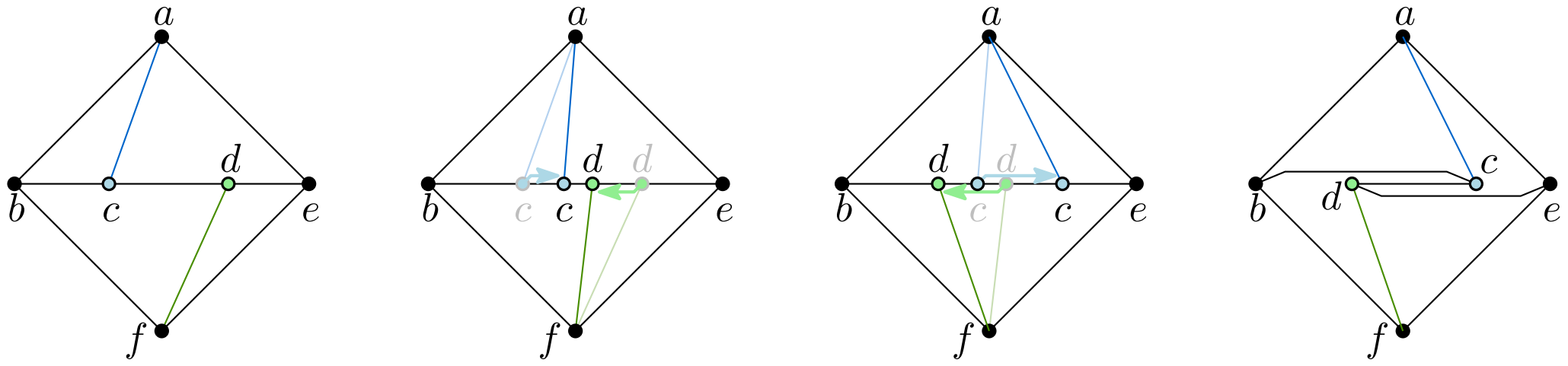

    \centering
    \startsubrow
    \begin{subfigure}[t]{0.23\linewidth}
        \centering
        \includegraphics[page=2]{figures/slider.pdf}
        \subcaption{Sliders}
        \label{fig:slider_start}
    \end{subfigure}
    \hfill
    \begin{subfigure}[t]{0.23\linewidth}
        \centering
        \includegraphics[page=3]{figures/slider.pdf}
        \samesubrow
        \subcaption{Independent moves}
        \label{fig:slider_move}
    \end{subfigure}
    \hfill
    \begin{subfigure}[t]{0.23\linewidth}
        \centering
        \includegraphics[page=4]{figures/slider.pdf}
        \samesubrow
        \subcaption{Passing sliders}
        \label{fig:slider_pass}
    \end{subfigure}
    \hfill
    \begin{subfigure}[t]{0.23\linewidth}
        \centering
        \includegraphics[page=5]{figures/slider.pdf}
        \samesubrow
        \subcaption{Actual edges}
        \label{fig:slider_pass_help}
    \end{subfigure}
    \caption{Example of the second claim when $\triangle$ is not $K_3$ (a). The two sliders can move independently from each other (b) and specifically past each other (c). After passing each other, the drawing contains overlapping edges. The actual edge connections are indicated in a non-straight-line drawing (d) for readability.}
    \label{}
\end{figure}

Additionally, inserting a slider into specific faces of an area-universal graph can preserve area-universality.
\begin{lemma}\label{lem:strongAU}
For a given set of colinearity constraints, let $G$ be an $O$-area-universal plane graph with a face $f$ that is either
\begin{enumerate}
    \item a triangular face $v_i, v_j, v_k$, or
    \item a face $v_1, \dots, v_m$ such that for some $1\leq i<j<k\leq m$, $G$ fulfills the colinearity constraint $(v_i, \dots, v_j), (v_j, \dots, v_k)$ and $(v_k, \dots, v_m, v_1, \dots, v_i)$.
\end{enumerate}
Then the graph $G'$ obtained
by identifying the vertices $a,b$ and $c$ of a slider $H$ with the three vertices $v_i, v_j, v_k$ of $f$ (while not identifying $x$ with any vertices of $G$) is $O$-area-universal.
\end{lemma}
\begin{proof}
    The first case follows immediately from Observation~\ref{obs:slider-universality}.
    For the second case, consider the plane graph in Figure~\ref{fig:slider_start} where the edges $bc, cd$, and $de$ are constrained to be collinear.
    For this graph to be area-universal, we need to be able to continuously slide the vertices $c$ and $d$ independently of each other on the line segment from $b$ to $e$ (Figure~\ref{fig:slider_move}).
    This reduces to being able to move $c$ and $d$ past each other (Figure~\ref{fig:slider_pass}).
    Since our setting allows for degenerate drawings in which vertices are contained in edges to which they are not incident, this is indeed possible and is shown in Figure~\ref{fig:slider_pass_help}.
\end{proof}

The operation of inserting a slider into a graph as in Lemma~\ref{lem:strongAU} is called a \emph{slider insertion}.
This allow us to define pseudo partial plane 3-tree recursively as follows.

\begin{definition}\label{def:ppp3t}
A graph $G$ is a pseudo partial plane 3-tree if it is either a $K_3$ or it can be obtained from a pseudo partial plane 3-tree $G'$ via one of the following three operations:
\begin{enumerate}
    \item insertion of a slider %
    \item insertion of a degree 2 vertex inside a triangle, or
    \item insertion of a degree 3 vertex inside a triangle.
\end{enumerate} 
\end{definition}

Since slider insertion preserves area universality by Lemma~\ref{lem:strongAU}, we can state the following observation.

\begin{observation}\label{lem:ppp3t-area-universal}
    Pseudo partial plane 3-tree are area-universal.
    Moreover if a pseudo partial plane 3-tree $G'$ is $O$-area-universal then $G$ (as obtained in Definition~\ref{def:ppp3t}) is $O$-area-universal or (in the case of a slider insertion) $(O\cup \{(b,x,c)\})$-area-universal.
\end{observation}

The last thing to do is to account for colinearity constraints in our definition of face-maintaining edge contractions.
For a graph with colinearity constraints $O$, we say that an edge contraction is face maintaining if it is face maintaining in all possible graphs that result from contracting a subset or all of the colinear edges (note that this includes, e.g., for a colinearity constraint $(a,b,c,d)$ contracting only $ab$ and $bc$ but not $cd$).

\begin{figure}
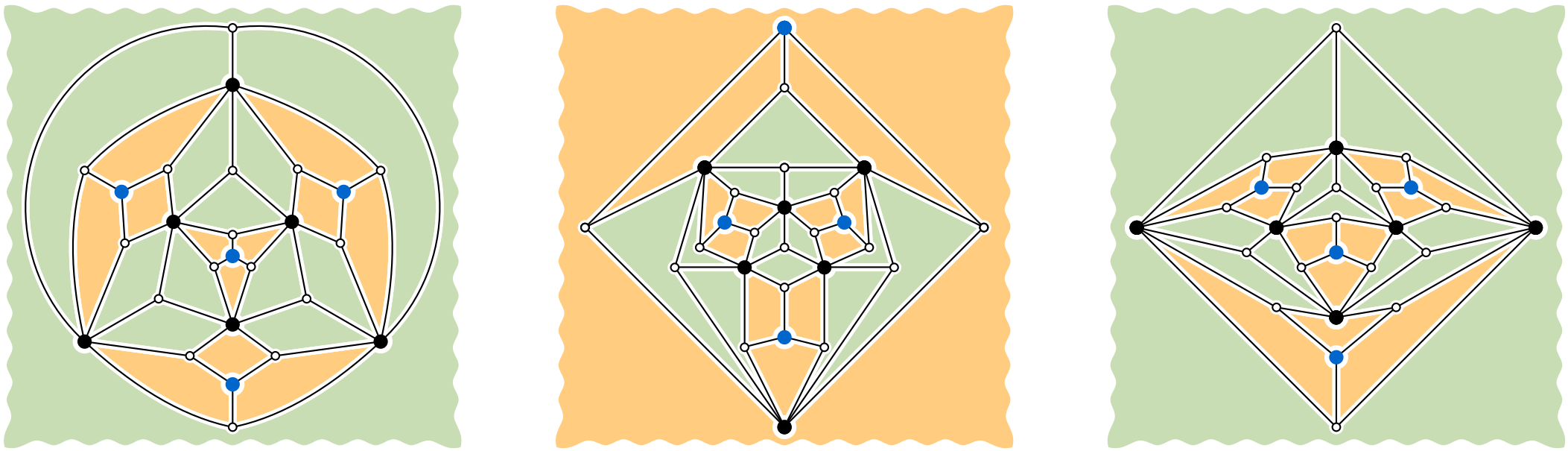

    \centering
    \startsubrow
    \begin{subfigure}[t]{.3\linewidth}
        \centering
        \includegraphics[page=16]{figures/counter_example.pdf}
        \subcaption[t]{Different types of faces}
        \label{fig:choice-of-outer-face}
    \end{subfigure}
    \hfill
    \begin{subfigure}[t]{.3\linewidth}
        \centering
        \includegraphics[page=23]{figures/ctrexample_outerface_1.pdf}
        \samesubrow
        \subcaption[t]{First outer face}
        \label{fig:choice-of-outer-face_a}
    \end{subfigure}
    \hfill
    \begin{subfigure}[t]{.3\linewidth}
        \centering
        \includegraphics[page=8]{figures/ctrexample_outerface_2.pdf}
        \samesubrow
        \subcaption[t]{Second outer face}
        \label{fig:choice-of-outer-face_b}
    \end{subfigure}
    \caption{The graph $Q_{26}$ has only two different types of faces up to embedding-preserving isomorphism. The two types are colored green and yellow, respectively in the drawing of Figure~\ref{fig:counter_construction} (a) as well as in the drawings used for Figures~\ref{fig:q26_a} (b) and~\ref{fig:q26_b} (c).}
    \label{fig:choice-of-outer-face_general}
\end{figure}

We are now prepared to state the underlying statement of proving $Q_{26}$ area-universal.

\begin{theorem}\label{new_method}
Let $G$ be a plane graph. If there exists a sequence of additions of colinearity constraints $O$ and face-maintaining edge contractions that transforms $G$ into a pseudo partial plane 3-tree that fulfills $O$, then $G$ is area-universal.
\end{theorem}
\begin{proof}
    The theorem follows immediately from the fact that face maintaining edge contractions and the area-universality of pseudo partial planar 3-trees (Observation~\ref{lem:ppp3t-area-universal}).
\end{proof}

With Theorem~\ref{new_method} established, we are prepared to prove that $Q_{26}$ is area-universal in the next section.

\subsection{Area-Universality of \texorpdfstring{$Q_{26}$}{Q26}}

In Section~\ref{sec:main_result}, we employed face-maintaining edge contractions to turn a given graph into a graph that is known to be area-universal.
These steps were dependent on a fixed embedding, but independent of the choice of outer face in that embedding.

In contrast, the previous section used colinearity constraints, in addition to face-maintaining edge contractions.
This operation is inherently geometric and therefore might also dependent on the choice of outer face.
Hence, while $Q_{26}$ has, by construction, a fixed combinatorial embedding, its outer face can vary, so our new approach must be applied to each possible choice of outer face.
However the 24 total choices of outer face yield only two different plane graphs up to embedding-preserving isomorphism; the two possible choices are illustrated in Figure~\ref{fig:choice-of-outer-face}.

The proof strategy for either case is to present a sequence of face-maintaining edge contractions (recall the additional requirement for edge-contractions with colinearity constraints) and edge alignments to create colinearities, which yields a drawing $\Gamma$.
This is followed by a sequence of removal of slider edges, degree 2 vertices, and degree 3 vertices in triangular faces until a $K_3$ remains.
The inversion of the second sequence yields a constructions sequence for $\Gamma$, proving that $H$ is a pseudo partial planar 3-tree.
The application of this strategy to both cases shows that $Q_{26}$ is area-universal for any choice of outer face by Theorem~\ref{new_method} and therefore it is area-universal.
The sequences for both cases are shown in Figures~\ref{fig:q26_a} and ~\ref{fig:q26_b}.

\begin{figure}
    \centering
    \startsubrow
    \begin{subfigure}[t]{.3\linewidth}
        \centering
        \includegraphics[width=.9\linewidth,page=24]{figures/ctrexample_outerface_1.pdf}
        \subcaption{Choice of outer face}
    \end{subfigure}
    \hfill
    \begin{subfigure}[t]{.3\linewidth}
        \centering
        \includegraphics[width=.9\linewidth,page=9]{figures/ctrexample_outerface_1.pdf}
        \samesubrow
        \subcaption{Straightening}
    \end{subfigure}
    \hfill
    \begin{subfigure}[t]{.3\linewidth}
        \centering
        \includegraphics[width=.9\linewidth,page=10]{figures/ctrexample_outerface_1.pdf}
        \samesubrow
        \subcaption{Straightening \& Contraction}
    \end{subfigure}
    \startsubrow
    \begin{subfigure}[t]{.3\linewidth}
        \centering
        \includegraphics[width=.9\linewidth,page=11]{figures/ctrexample_outerface_1.pdf}
        \subcaption{Straightening \& Contraction}
    \end{subfigure}
    \hfill
    \begin{subfigure}[t]{.3\linewidth}
        \centering
        \includegraphics[width=.9\linewidth,page=12]{figures/ctrexample_outerface_1.pdf}
        \samesubrow
        \subcaption{Straightening \& Contraction}
    \end{subfigure}
    \hfill
    \begin{subfigure}[t]{.3\linewidth}
        \centering
        \includegraphics[width=.9\linewidth,page=13]{figures/ctrexample_outerface_1.pdf}
        \samesubrow
        \subcaption{Straightening \& Contraction}
    \end{subfigure}
    \startsubrow
    \begin{subfigure}[t]{.3\linewidth}
        \centering
        \includegraphics[width=.9\linewidth,page=14]{figures/ctrexample_outerface_1.pdf}
        \subcaption{Resulting graph $H$}
    \end{subfigure}
    \hfill
    \begin{subfigure}[t]{.3\linewidth}
        \centering
        \includegraphics[width=.9\linewidth,page=15]{figures/ctrexample_outerface_1.pdf}
        \samesubrow
        \subcaption{Vertex \& slider removal}
    \end{subfigure}
    \hfill
    \begin{subfigure}[t]{.3\linewidth}
        \centering
        \includegraphics[width=.9\linewidth,page=16]{figures/ctrexample_outerface_1.pdf}
        \samesubrow
        \subcaption{Vertex removal}
    \end{subfigure}
    \startsubrow
    \begin{subfigure}[t]{.3\linewidth}
        \centering
        \includegraphics[width=.9\linewidth,page=17]{figures/ctrexample_outerface_1.pdf}
        \subcaption{Slider removal}
    \end{subfigure}
    \hfill
    \begin{subfigure}[t]{.3\linewidth}
        \centering
        \includegraphics[width=.9\linewidth,page=18]{figures/ctrexample_outerface_1.pdf}
        \samesubrow
        \subcaption{Slider removal}
    \end{subfigure}
    \hfill
    \begin{subfigure}[t]{.3\linewidth}
        \centering
        \includegraphics[width=.9\linewidth,page=19]{figures/ctrexample_outerface_1.pdf}
        \samesubrow
        \subcaption{Vertex removal}
    \end{subfigure}
    \startsubrow
    \begin{subfigure}[t]{.3\linewidth}
        \centering
        \includegraphics[width=.9\linewidth,page=20]{figures/ctrexample_outerface_1.pdf}
        \subcaption{Slider removal}
    \end{subfigure}
    \hfill
    \begin{subfigure}[t]{.3\linewidth}
        \centering
        \includegraphics[width=.9\linewidth,page=21]{figures/ctrexample_outerface_1.pdf}
        \samesubrow
        \subcaption{Vertex removal}
    \end{subfigure}
    \hfill
    \begin{subfigure}[t]{.3\linewidth}
        \centering
        \includegraphics[width=.9\linewidth,page=22]{figures/ctrexample_outerface_1.pdf}
        \samesubrow
        \subcaption{Resulting $K_3$}
    \end{subfigure}
    \caption{Proof of area-universality of $Q_{26}$ under the first choice of outer face. Addition of colinearity constraints (straightening) is indicated in red, edges which are forced to be colinear after straightening are drawn in red. Face-maintaining edge contractions are indicated in yellow, vertices that are the result of an edge contraction are filled yellow. For the second sequence, the removal of vertices of degree 2 or 3 from a triangular face is highlighted in green, slider removals are highlighted in blue.}
    \label{fig:q26_a}
\end{figure}

\begin{figure}
    \centering
    \startsubrow
    \begin{subfigure}[t]{.3\linewidth}
        \centering
        \includegraphics[width=.9\linewidth,page=22]{figures/ctrexample_outerface_2.pdf}
        \subcaption{Choice of outer face}
    \end{subfigure}
    \hfill
    \begin{subfigure}[t]{.3\linewidth}
        \centering
        \includegraphics[width=.9\linewidth,page=9]{figures/ctrexample_outerface_2.pdf}
        \samesubrow
        \subcaption{Straightening}
    \end{subfigure}
    \hfill
    \begin{subfigure}[t]{.3\linewidth}
        \centering
        \includegraphics[width=.9\linewidth,page=10]{figures/ctrexample_outerface_2.pdf}
        \samesubrow
        \subcaption{Straightening}
    \end{subfigure}
    \startsubrow
    \begin{subfigure}[t]{.3\linewidth}
        \centering
        \includegraphics[width=.9\linewidth,page=11]{figures/ctrexample_outerface_2.pdf}
        \subcaption{Contraction}
    \end{subfigure}
    \hfill
    \begin{subfigure}[t]{.3\linewidth}
        \centering
        \includegraphics[width=.9\linewidth,page=12]{figures/ctrexample_outerface_2.pdf}
        \samesubrow
        \subcaption{Contraction}
    \end{subfigure}
    \hfill
    \begin{subfigure}[t]{.3\linewidth}
        \centering
        \includegraphics[width=.9\linewidth,page=13]{figures/ctrexample_outerface_2.pdf}
        \samesubrow
        \subcaption{Contraction}
    \end{subfigure}
    \startsubrow
    \begin{subfigure}[t]{.3\linewidth}
        \centering
        \includegraphics[width=.9\linewidth,page=14]{figures/ctrexample_outerface_2.pdf}
        \subcaption{Resulting graph $H$}
    \end{subfigure}
    \hfill
    \begin{subfigure}[t]{.3\linewidth}
        \centering
        \includegraphics[width=.9\linewidth,page=15]{figures/ctrexample_outerface_2.pdf}
        \samesubrow
        \subcaption{Vertex \& slider removal}
    \end{subfigure}
    \hfill
    \begin{subfigure}[t]{.3\linewidth}
        \centering
        \includegraphics[width=.9\linewidth,page=16]{figures/ctrexample_outerface_2.pdf}
        \samesubrow
        \subcaption{Vertex removal}
    \end{subfigure}
    \startsubrow
    \begin{subfigure}[t]{.3\linewidth}
        \centering
        \includegraphics[width=.9\linewidth,page=17]{figures/ctrexample_outerface_2.pdf}
        \subcaption{Vertex removal}
    \end{subfigure}
    \hfill
    \begin{subfigure}[t]{.3\linewidth}
        \centering
        \includegraphics[width=.9\linewidth,page=18]{figures/ctrexample_outerface_2.pdf}
        \samesubrow
        \subcaption{Slider removal}
    \end{subfigure}
    \hfill
    \begin{subfigure}[t]{.3\linewidth}
        \centering
        \includegraphics[width=.9\linewidth,page=19]{figures/ctrexample_outerface_2.pdf}
        \samesubrow
        \subcaption{Vertex removal}
    \end{subfigure}
    \startsubrow
    \begin{subfigure}[t]{.3\linewidth}
        \centering
        \includegraphics[width=.9\linewidth,page=20]{figures/ctrexample_outerface_2.pdf}
        \subcaption{Vertex removal}
    \end{subfigure}
    \quad
    \begin{subfigure}[t]{.3\linewidth}
        \centering
        \includegraphics[width=.9\linewidth,page=21]{figures/ctrexample_outerface_2.pdf}
        \samesubrow
        \subcaption{Resulting $K_3$}
    \end{subfigure}
    \caption{Proof of area-universality of $Q_{26}$ under the second choice of outer face. Addition of colinearity constraints (straightening) is indicated in red, edges which are forced to be colinear after straightening are drawn in red. Face-maintaining edge contractions are indicated in yellow, vertices that are the result of an edge contraction are filled yellow. For the second sequence, the removal of vertices of degree 2 or 3 from a triangular face is highlighted in green, slider removals are highlighted in blue.}
    \label{fig:q26_b}
\end{figure}

\begin{proposition}
    The graph $Q_{26}$ is area-universal.
\end{proposition}

\section{Conclusion and Open Problems}\label{sec:conclusion}
We investigated the central question of settling the conjecture that all quadrangulations are area-universal. While the general question remains unsettled, we used an automated verification approach to show that every quadrangulation on up to 35 vertices is area-universal, significantly improving the previously known bound of 13.
We also proved that the automated strategy cannot extend the bound further by providing a graph on 26 vertices for which our method fails.
We also show that this graph is nevertheless still area-universal and the proof for this requires a different manual strategy.
This leaves us with a number of further research questions.
\begin{enumerate}
	\item Which existing known area-universal graph classes (e.g., triangulations with a p-order) are possible as targets of sequences of face-maintaining edge contractions?
    \item Can the manual method of including path straightening and slider removal, which was used to prove the area-universality of $Q_{26}$ be automated?
    \item If so, does this method fail? Up to which $n$ can it be used to prove all quadrangulations area-universal?
	\item And finally, of course, are all quadrangulations area-universal?
\end{enumerate}

\bibliography{bibliography}

\end{document}